%% file: main.tex
\documentclass[11pt,a4paper]{article}

\usepackage[T1]{fontenc}
\usepackage[english]{babel}
\usepackage{amsmath}
\usepackage{lmodern}
\usepackage{mathpazo}
\usepackage{microtype}
\usepackage[hmargin=2.5cm,vmargin=3cm,headheight=40pt,headsep=20pt]{geometry}
\usepackage{fancyhdr}
\usepackage{graphicx}
\usepackage{wrapfig}
\usepackage{needspace}
\usepackage{booktabs}
\usepackage{makecell}
\usepackage{caption}
\usepackage{enumitem}
\usepackage{titlesec}
\usepackage[numbers,square,sort&compress]{natbib}
\usepackage{xcolor}
\usepackage{xurl}
\usepackage[hyperfootnotes=false]{hyperref}

\definecolor{citeblue}{HTML}{1976D2}
\hypersetup{colorlinks=true,linkcolor=black,citecolor=citeblue,urlcolor=blue!50!black}

\setlist[itemize]{noitemsep,topsep=4pt}
\titleformat{\section}{\bfseries\fontsize{13}{14}\selectfont}{\thesection.}{0.5em}{}
\titleformat{\subsection}{\bfseries}{\thesubsection.}{0.5em}{}
\titleformat{\subsubsection}{\bfseries\itshape}{\thesubsubsection.}{0.5em}{}
\titleformat{\paragraph}[runin]{\normalfont\normalsize\bfseries}{\theparagraph}{0pt}{}
\titlespacing*{\section}{0pt}{3ex plus 4pt minus 3pt}{5pt}
\titlespacing*{\subsection}{0pt}{2.5ex plus 3pt minus 2pt}{2pt}
\titlespacing*{\subsubsection}{0pt}{2ex plus 2.5pt minus 1.5pt}{2pt}
\titlespacing*{\paragraph}{0pt}{1ex plus 0.5ex minus 0.2ex}{1em}
\DeclareCaptionLabelSeparator{pipe}{ \textbar\ }
\makeatletter
\renewcommand{\maketitle}{%
  \begin{center}
    {\bfseries\fontsize{16}{20}\selectfont\@title\par}
    \ifx\@author\@empty\else
      \vspace{1em}
      \begin{tabular}{c}\@author\end{tabular}\par
    \fi
  \end{center}
}
\makeatother
\renewenvironment{abstract}{%
  \begin{center}\large\bfseries\abstractname\end{center}
  \setlength{\parindent}{0pt}
}{\par}

\newcommand{\Me}{InvisiViT}

\newcommand{\projectmark}{%
  \IfFileExists{logo/invisivit.pdf}{%
    \includegraphics[width=117pt,height=29pt,keepaspectratio]{logo/invisivit.pdf}%
  }{%
    \sffamily\bfseries\fontsize{21}{23}\selectfont
    \textcolor[HTML]{30383B}{Invisi}\textcolor[HTML]{247570}{ViT}%
  }%
}
\fancypagestyle{firstpage}{%
  \fancyhf{}
  \fancyhead[L]{\projectmark}
  \fancyhead[R]{\includegraphics[width=35pt]{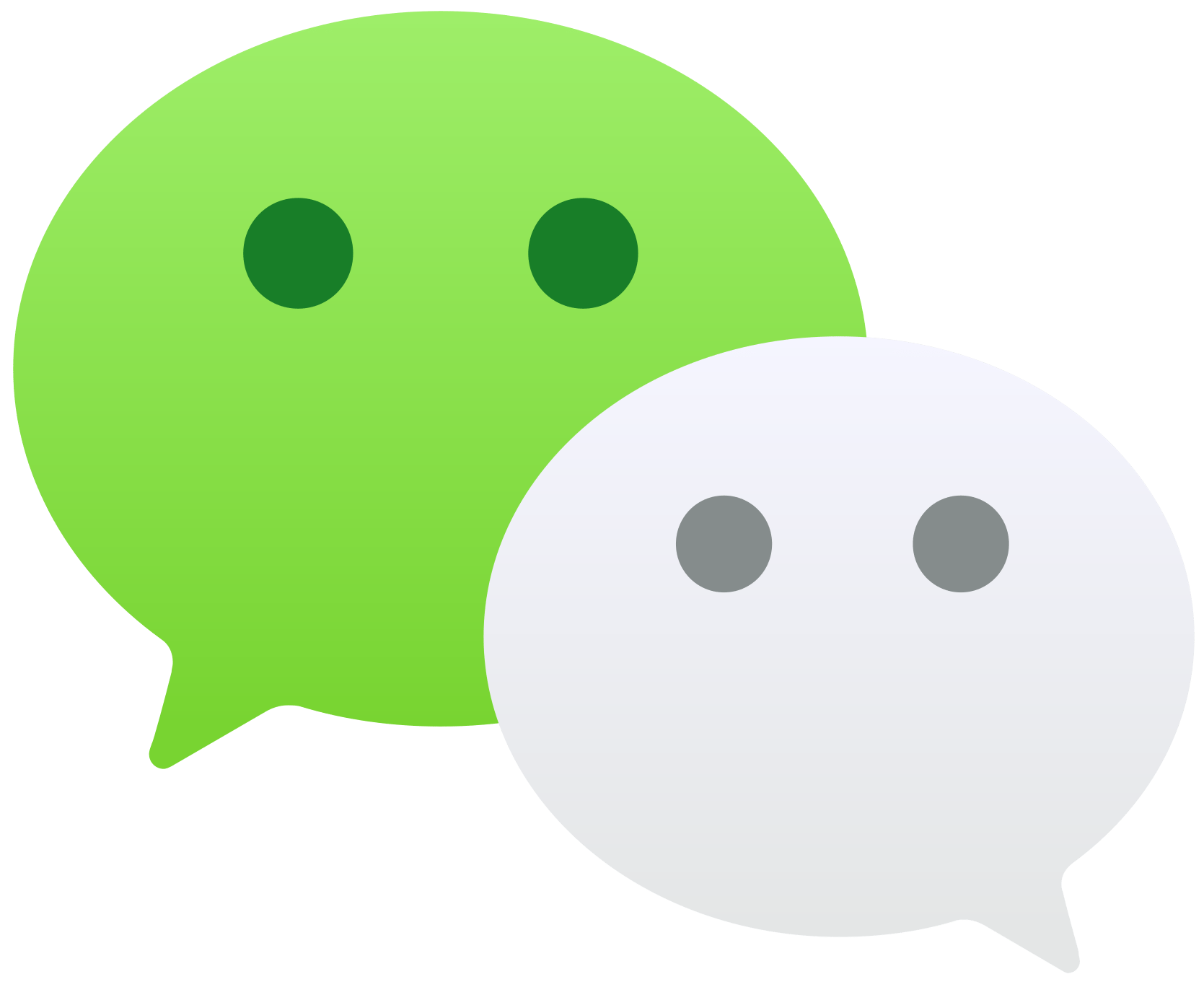}}
  
  \fancyfoot[C]{\thepage}
}

\title{\Me{}: Disaggregated VLM Pretraining at Near-LLM Speed}
\author{%
  \bfseries Fan Zhang$^{1,\ast}$, Yuheng He$^{2,\ast,\ddagger}$,
  Shaoxun Zeng$^{1,\ast}$, Yang Yu$^{1,\ast}$, Xinyu Gao$^{1,\ast}$ \\[5pt]
  \bfseries Youmin Chen$^{2,\dagger}$, Feifei Zhang$^{1}$,
  Jijun Chi$^{1}$, Xuyang Ao$^{1}$, Laiyi Li$^{1}$ \\[5pt]
  \bfseries Shaohong Fu$^{1}$, Wenteng Liang$^{1}$, Yinuo Zhao$^{1}$,
  Yuwen Chen$^{1}$ \\[8pt]
  $^{1}$WeChat AI, Tencent\qquad $^{2}$Shanghai Jiao Tong University
}
\date{}

\begin{document}

\maketitle
\thispagestyle{firstpage}
\begingroup
\renewcommand{\thefootnote}{\fnsymbol{footnote}}
\footnotetext[1]{Equal contribution.}
\footnotetext[2]{Corresponding author: Youmin Chen (\texttt{chenyoumin@sjtu.edu.cn}).}
\footnotetext[3]{Work done during an internship at Tencent.}
\endgroup
\input{chap/abstract}

\input{chap/intro}
\input{chap/motivation}
\input{chap/design}
\input{chap/evaluation}
\input{chap/related}
\input{chap/conclusion}

\bibliographystyle{abbrvnat}
\bibliography{refs}

\end{document}

%% file: chap/abstract.tex
\begin{abstract}

Existing VLM training systems face an undesirable trade-off between the operational simplicity of disaggregation and the execution efficiency of co-location. We present \Me{}, a disaggregated VLM pretraining system that brings VLM training close to the execution efficiency of LLM training. The key insight behind \Me{} is that two intrinsic asymmetries of VLMs can be exploited to eliminate vision-induced bubbles:
first, the vision model (e.g., ViT) can cheaply reconstruct its activations from raw inputs, allowing \Me{} to break the memory-induced dependencies of 1F1B scheduling and advance visual feature production independently of backward progress; second, text-only sequences are inherently independent of vision computation, allowing \Me{} to repack and reorder microbatches to hide vision computation at both update boundaries. \Me{} also exploits media reuse to minimize redundant cross-datacenter data transfers. On a cluster with up to 272 GPUs running dense and MoE Qwen3.5 models,
\Me{} achieves 1.23$\times$--1.56$\times$ the throughput of disaggregated baselines and 1.03$\times$--1.22$\times$ that of the co-located baseline.
\end{abstract}

%% file: chap/intro.tex
\section{Introduction}\label{sec:intro}

Vision-language models (VLMs) have become a cornerstone of modern foundation models, extending large language models
(LLMs) with a vision encoder, typically a Vision Transformer (ViT), to jointly process text, images, and
video~\cite{qwen-vl,kimi-k25,deepseek-vl, qwen3.5}.
At first glance, VLM pretraining appears only marginally more complex than text-only LLM pretraining: the ViT is
orders of magnitude smaller than the LLM (typically 0.3--0.7B parameters) and accounts for only a small fraction of overall compute.

In production clusters, however, this small encoder often dictates end-to-end training efficiency.
Existing VLM training systems face an uneasy trade-off between modularity and efficiency.
\emph{Disaggregated} systems such as DistTrain~\cite{disttrain} and Megatron-MIMO~\cite{megatron-mimo} isolate the
ViT and LLM onto separate GPU pools so the LLM can reuse mature text-only parallelism and memory configurations
directly.
Yet even with dedicated ViT GPUs to match average demand, cross-component stalls leave state-of-the-art
disaggregated baselines at only 57.5\%--81.7\% of LLM-only execution efficiency.

To recover this loss, recent \emph{co-located} systems~\cite{optimus,dip,megascale-omni,kimi-k25} share one GPU pool
across modalities.
While co-location outperforms disaggregated baselines, sharing HBM across heterogeneous modules tightly
couples memory budgets, complicates parallelism tuning, and introduces costly operational compromises at production
scale.
This tension raises a central question: \emph{can disaggregated VLM training eliminate vision-induced bubbles so that
VLM training matches both the execution efficiency and operational simplicity of LLM training?}

Prior work has identified multimodal data heterogeneity and vision pipeline boundaries as major sources of
VLM training stalls~\cite{disttrain,dip,megascale-omni}.
Profiling Qwen3.5~\cite{qwen3.5} training on our production dataset confirms that these stalls remain severe
despite existing scheduling optimizations. We categorize these stalls into two structural classes.
First, \emph{vision-coupling bubbles} occur mid-update when the LLM stalls waiting for visual features; ViT--LLM workload asymmetry and heavier ViT backward passes repeatedly prevent the encoder from producing upcoming features on time.
Second, \emph{vision-boundary bubbles} occur at the head and tail of every update, where the LLM waits for initial
visual features to begin and for trailing ViT backward passes to finish before the optimizer step. Heuristic microbatch reordering~\cite{disttrain} offers only best-effort mitigation for both, leaving substantial stalls intact.
In large-scale data- and expert-parallel training, collective synchronizations rapidly propagate stalls originating on a
single ViT rank across all LLM GPUs.

To eliminate both classes of bubbles without modifying LLM schedules, we present \Me{}, a
disaggregated VLM pretraining system built on two observations:
\begin{itemize}
\item \textbf{Decoupling ViT execution.}
We observe that coupled 1F1B scheduling is what exposes ViT--LLM asymmetry as mid-update bubbles, forcing ViT
forwards to wait for backward passes to reclaim activation memory.
Because the ViT sits at the pipeline head, it can discard intermediate activations and cheaply recompute them from
raw inputs (already standard practice for curbing ViT activation memory on high-resolution images and long
videos), breaking this memory-induced dependency.
Building on this observation, \Me{} introduces \emph{Decoupled ViT (DViT)} to remove the coupled 1F1B schedule
and run an asynchronous \emph{forward-first} schedule, ensuring a steady supply of visual features and eliminating
vision-coupling bubbles.
\item \textbf{Hiding boundary bubbles with text-only work.}
We observe that text-only sequences require no ViT computation, so placing text-only microbatches at both ends of
an update can overlap initial ViT forward and trailing ViT backward passes with independent LLM execution.
In practice, however, although text-only sequences contribute $\sim$69\% of training tokens in our production
dataset, hybrid packing~\cite{megascale-omni} disperses them across mixed microbatches, leaving only 0.02\%
text-only microbatches.
To expose and exploit this latent independence, \Me{} introduces \emph{Microbatch Repacking} to recover text-only
microbatches within each update and \emph{Boundary Reordering} to schedule them at both update boundaries, hiding
vision-boundary bubbles while preserving exact training equivalence.
\end{itemize}

We implement \Me{} on Megatron-MIMO and evaluate it across three Qwen3.5 variants (35B-A3B,
122B-A10B, and 27B) on clusters of up to 272 GPUs.
\Me{} achieves 98.00\%--99.96\% of LLM-only execution speed across all configurations, delivering $1.35\times$--$1.56\times$ higher per-GPU
throughput than Megatron-MIMO, $1.23\times$--$1.31\times$ over DistTrain, and $1.03\times$--$1.22\times$ over
co-located DEP.

Beyond execution bubbles, we also examine the petabyte-scale VLM data-access path.
We find that remote media fetching rarely stalls GPUs; instead, cross-datacenter transfer cost becomes the primary concern.
Exploiting source-local \emph{media-object} reuse under global shuffling together with deterministic training
plans, our \emph{plan-aware media cache} eliminates 100\% of redundant traffic (25.9\% of total reads in a
478.2\,TB subset) using a 60\,TB cache, versus 25.7\% for LRU.

%% file: chap/motivation.tex
\section{Background}
  \label{sec:background}

  \subsection{VLM Pretraining}

  \begin{wrapfigure}{r}{0.55\linewidth}
    \centering
    \captionsetup{skip=4pt}
    \includegraphics[width=\linewidth]{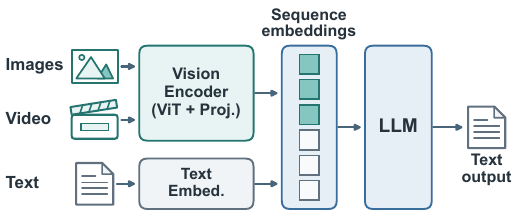}
    \caption{Overview of VLM architecture. Shaded teal blocks denote visual embeddings from the vision encoder.}
    \label{fig:vlm_architecture}
  \end{wrapfigure}
Vision-language models (VLMs) combine a vision encoder with a large
language model (LLM) to process text, images, and video, enabling tasks
such as document analysis, video understanding, and interactive GUI
agents. Figure~\ref{fig:vlm_architecture} illustrates the forward computation of a VLM. The vision encoder, typically a Vision Transformer (ViT), extracts features from input images or video frames, which are then mapped into the LLM's embedding space by a projector. The resulting visual embeddings are inserted into designated positions in the text token embedding sequence, forming the input to the LLM.

  As in LLM training, VLM pretraining proceeds in discrete \emph{updates}, each representing one unit of parameter
  optimization: the model processes the data assigned to the update, aggregates gradients, and then
  applies an optimizer step. The data within an update is organized into \emph{microbatches}, each forming a unit of
  forward and backward computation. A microbatch packs one or more training \emph{sequences},
  each containing text and, when applicable, associated visual inputs.

  VLM pretraining typically alternates between keeping the vision encoder frozen and jointly
  training both the vision encoder and the LLM. In industrial VLM pretraining practice~\cite{qwen-vl, kimi-k25,
  deepseek-vl}, joint ViT--LLM training accounts for the vast majority of total training budget (e.g., over 90\% of tokens), and is therefore the primary focus of this paper. This training regime imposes strict bidirectional data
  dependencies for every microbatch containing visual inputs: before LLM forward computation can begin, the ViT must
  finish computing and publishing the corresponding visual features; before ViT backward computation can begin, LLM
  backward computation must complete to supply the feature gradients.

  To scale this training across large GPU clusters, VLM pretraining combines several forms of parallelism. Data
  parallelism (DP) distributes training data across model replicas, which aggregate parameter gradients before the
  optimizer step. Tensor parallelism (TP) partitions tensor computations within model layers, while context
  parallelism (CP) partitions inputs along the sequence dimension. Pipeline parallelism (PP) partitions consecutive
  model layers into stages assigned to different groups of GPUs. In mixture-of-experts (MoE) models, expert
  parallelism (EP) distributes experts across GPUs, requiring token dispatch and output combination among
  participating ranks.

  \subsection{Disaggregation vs.\ Co-location}

  VLM pretraining can adopt either a \emph{disaggregated} or a \emph{co-located}
  layout. Early VLM training systems extended monolithic LLM frameworks such as Megatron-LM~\cite{megatron} by attaching the vision encoder directly to the LLM pipeline under
  a shared parallelism strategy. Unfortunately, the ViT and the LLM exhibit pronounced
  \emph{model heterogeneity}: they differ sharply in parameter count, hidden
  dimension, and compute intensity, so forcing a uniform parallelism strategy and
  stage placement across both modules causes severe pipeline load imbalance and
  memory skew~\cite{disttrain}. To address this model heterogeneity,
  DistTrain~\cite{disttrain} (and later Megatron-MIMO~\cite{megatron-mimo})
  introduced a disaggregated layout that allocates separate GPU pools to
  the ViT and the LLM, connected via feature and gradient exchanges. This separation enables
  independent model orchestration: each component can adopt a
  parallelism strategy suited to its architecture (e.g., pure DP for
  the narrow ViT vs.\ hybrid multi-dimensional parallelism for the LLM) and
  receive a GPU allocation matched to its average compute demand to reduce
  stage-imbalance bubbles. At the same time, separate GPU pools isolate
  ViT and LLM parameters, optimizer states, and activations, allowing the LLM to
  reuse standard text-only training configurations directly.

  However, separate GPU pools do not guarantee independent
  execution, as joint training still requires bidirectional feature and
  gradient exchanges across the ViT--LLM boundary.
  Existing disaggregated systems coordinate this boundary by treating the ViT as an upstream pipeline stage before the LLM under a joint one-forward,
  one-backward (1F1B) schedule. Regardless of how the LLM schedules
  computation internally, the ViT follows a 1F1B pattern across the
  microbatches of an update: after a warmup phase that produces initial
  visual features, it alternates one forward pass and one backward pass
  (each consuming feature gradients returned by the LLM), and finally
  drains the remaining backward passes before the optimizer step. While
  this schedule bounds in-flight microbatches and ViT activation memory,
  it couples ViT progress to a fixed forward--backward order and to LLM
  gradient arrival, leading to substantial cross-component stalls (we quantify the overhead of disaggregation in \S\ref{sec:vision_execution_overhead}).

  To address this inefficiency, recent systems turned to a
  \emph{co-located} layout~\cite{optimus,dip,megascale-omni}, placing
  the ViT and the LLM on the same GPUs and dynamically switching
  between them to reuse LLM hardware and hide vision work inside LLM
  idle periods. Co-location delivers a substantial advantage
  over disaggregated baselines: in our evaluation~(\S\ref{sec:e2e}), the
  co-located DEP~\cite{kimi-k25} achieves 11\%--46\% higher per-GPU throughput than
  Megatron-MIMO and 8\%--27\% over DistTrain.

  Despite these performance gains, this layout incurs significant operational and tuning overhead at production scale. Sharing
  HBM across ViT and LLM parameters, optimizer states, and activations tightly
  couples their memory budgets, creating severe memory pressure whenever model
  sizes, resolutions, or vision-encoder designs change.
  Relieving this pressure by adding GPUs is prohibitively expensive: under co-location, the total GPU count must be an integer multiple of an entire LLM data-parallel replica
  (or expert-parallel domain), which already spans hundreds of GPUs in
  large-scale MoE and long-context pretraining.
  Under a fixed cluster budget, training must resort to painful compromises, such as heavier activation recomputation and suboptimal
  parallelism adjustments (e.g., altering PP, CP, and EP degrees), alongside re-tuning the entire LLM deployment and managing complex
  shared-device co-scheduling. In our experience, these
  compromises alone incurred an overhead of over 220K GPU-hours
  on a single month-long training run, adding approximately \$500K in training costs.

  \section{Motivation}
  \label{sec:motivation}
   Disaggregated execution isolates ViT and LLM GPU resources, yet vision computation still introduces substantial overhead on the LLM training critical path. We quantify this \emph{vision-induced execution overhead} on production-scale VLM workloads and analyze why substantial bubbles persist even under state-of-the-art disaggregated scheduling.

   \subsection{Dataset Composition}
   \label{sec:dataset_composition}
  Our study is grounded in a petabyte-scale production VLM pretraining dataset including text-only sequences and multimodal sequences containing images and videos (e.g., natural scenes,
  documents, OCR, charts, web pages, and multi-frame clips).
  Sequences across modalities are globally shuffled and packed into fixed-length microbatches via
  \emph{hybrid packing}~\cite{megascale-omni} to eliminate padding and balance LLM compute.

  Because image resolutions, video lengths, and the mix of visual versus textual content vary widely, fixing total tokens stabilizes per-microbatch LLM execution time while causing
  per-microbatch ViT workload to fluctuate sharply across waves and replicas, setting the stage for the execution
  bubbles we quantify next.

  \subsection{Quantifying Vision-Induced Overhead}
  \label{sec:vision_execution_overhead}
  The vision encoder is substantially smaller than the LLM in terms of parameter count and thus requires far fewer compute resources. Matching the ViT's average throughput to the LLM's demand requires only 6\%--11\% of the total GPUs in our configurations. Yet even with sufficient ViT compute capacity, vision-induced bubbles persist, stalling execution across the whole GPU cluster and substantially prolonging each training step.
  To quantify this overhead, we introduce \emph{LLM attainment}, defined as:
  \[
    \mathrm{LLM\ attainment} = \frac{T_{\mathrm{replay}}}{T_{\mathrm{normal}}}
  \]
  where $T_{\mathrm{normal}}$ is the update time under normal execution and $T_{\mathrm{replay}}$ is the update time under an idealized replay oracle. The oracle precomputes and caches visual features for direct consumption by the LLM, bypassing both ViT forward and backward computation to eliminate vision-induced stalls. An attainment close to $1$ indicates that VLM training approaches the execution efficiency of LLM-only training.

  \begin{figure}[tbp]
    \centering
    \includegraphics[width=\linewidth]{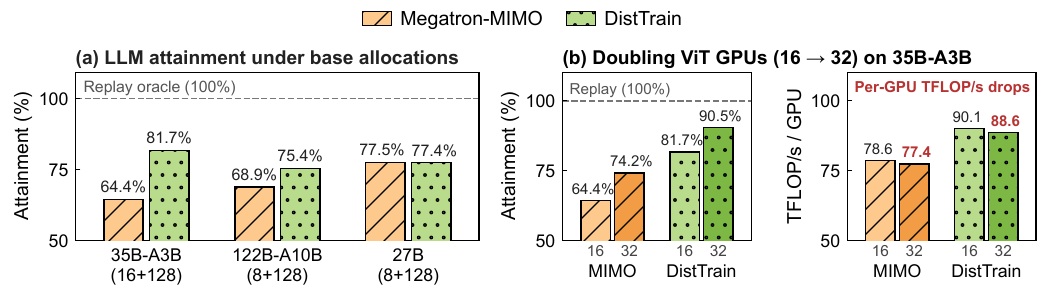}
    \caption{Vision-induced execution overhead on three Qwen3.5 workloads
      (\S\ref{sec:exp_setup}). (a) LLM attainment at the base allocations,
      shown as \texttt{(ViT+LLM)} GPU counts. (b) LLM attainment and
      compute throughput when scaling the 35B-A3B workload from 16 to 32
      ViT GPUs with 128 LLM GPUs. Compute throughput is averaged over all
      ViT and LLM GPUs.}
    \label{fig:motivation_attainment}
  \end{figure}

  We measure LLM attainment of disaggregated Megatron-MIMO~\cite{megatron-mimo} and DistTrain~\cite{disttrain} on three Qwen3.5 models: two MoE models (35B-A3B and 122B-A10B)
  and one dense model (27B). All models are trained with 32K-token packed microbatches and 32 waves per update.
  Each model runs on 128 LLM GPUs paired with a dedicated ViT pool sized to
  match average LLM throughput, denoted as \texttt{ViT+LLM} GPUs:
  \texttt{16+128} for 35B-A3B, and \texttt{8+128} for 122B-A10B and 27B.
  Because all three models share the same ViT architecture, variants with more
  active LLM parameters consume visual inputs more slowly and therefore require
  fewer ViT GPUs (full configurations appear in \S\ref{sec:exp_setup} and
  Table~\ref{tab:experiment_config}).

 Figure~\ref{fig:motivation_attainment}(a) reports the LLM attainment of Megatron-MIMO and DistTrain across Qwen3.5 model variants. Specifically, attainment ranges from 64.4\% to 77.5\% for Megatron-MIMO and reaches only 75.4\%--81.7\% under DistTrain, indicating that 18.3\%--24.6\% of GPU hours are lost due to vision-induced delays.

  A natural question is whether simply over-provisioning ViT GPUs can eliminate these delays. Figure~\ref{fig:motivation_attainment}(b) shows that doubling the ViT allocation on Qwen3.5-35B-A3B from 16 to 32 GPUs (+11.1\% total cluster GPUs, 144 to 160) is insufficient and counterproductive.
  Although LLM attainment rises from 64.4\% to 74.2\% for Megatron-MIMO and from 81.7\% to 90.5\% for DistTrain, vision-induced overhead remains significant. Worse, per-GPU compute throughput drops from 78.6 to 77.4\,TFLOP/s/GPU for Megatron-MIMO
   and from 90.1 to 88.6\,TFLOP/s/GPU for DistTrain, as depicted in Figure~\ref{fig:motivation_attainment}(b).
  Adding more ViT GPUs increases idle encoder capacity without removing the underlying scheduling and boundary dependencies that stall the LLM.

  \subsection{Why Vision-Induced Bubbles Persist}
  \label{sec:why_bubbles_persist}
  Prior studies have identified multimodal data heterogeneity and vision pipeline boundaries as major sources of training stalls~\cite{disttrain, dip, megascale-omni}. Our profiling of production-scale VLM workloads corroborates these findings and confirms that vision-induced stalls remain a substantial source of overhead despite existing scheduling optimizations. To better understand their underlying causes, we systematically categorize these stalls into two classes: \emph{vision-coupling bubbles} and \emph{vision-boundary bubbles}, and examine how their impact is amplified across the cluster by LLM collectives.

  \begin{figure}[!hb]
    \centering
    \captionsetup{skip=4pt}
    \includegraphics[width=\linewidth]{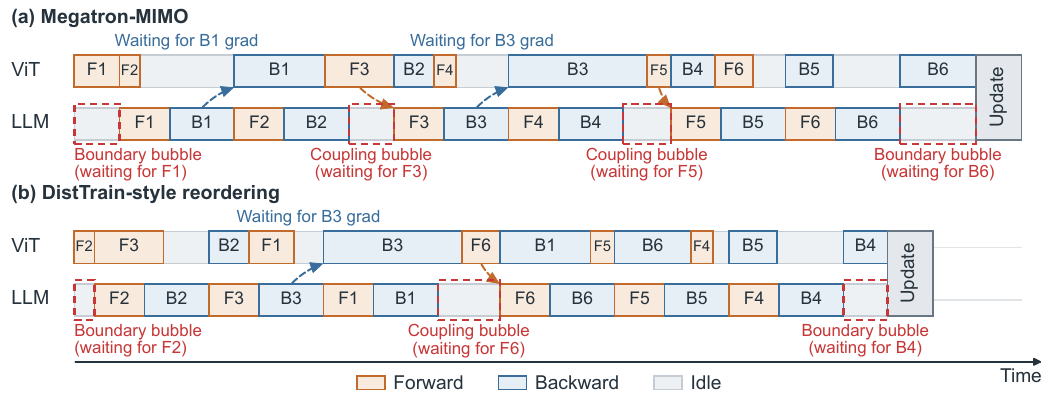}
    \caption{Illustrative execution timelines for (a)~Megatron-MIMO and
      (b)~DistTrain-style microbatch reordering. Blue and orange arrows highlight gradient-arrival and feature-delivery dependencies that
      expose vision-coupling bubbles.}
    \label{fig:coupled_scheduling}
  \end{figure}
\begin{figure}[tbp]
    \centering
    \captionsetup{skip=4pt}
    \includegraphics[width=0.78\linewidth]{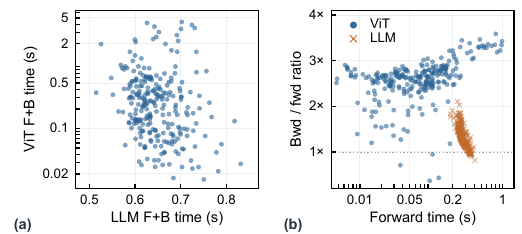}
    \caption{Measured execution-time asymmetry across all 256 paired microbatches of one Qwen3.5-27B update under Megatron-MIMO.
      \texttt{F+B} denotes forward plus backward time; the $y$-axis in (a) and $x$-axis in (b) use log scales.}
    \label{fig:microbatch_workload}
  \end{figure}

  \paragraph{Vision-coupling bubbles.}
  A \emph{vision-coupling bubble} occurs mid-update when the LLM is ready to execute a microbatch but must stall because its visual features have not yet been published (Figure~\ref{fig:coupled_scheduling}(a)). Such bubbles
  arise even with sufficient average ViT capacity because two forms of asymmetry, between the two components and within the ViT itself, collide with the coupled 1F1B schedule (\S\ref{sec:background}):

  \emph{(1)~ViT--LLM workload asymmetry.} Because of multimodal data heterogeneity, the execution time of visual and language models does not scale proportionally across microbatches. As shown in Figure~\ref{fig:microbatch_workload}(a), across all 256 paired microbatches of a representative Qwen3.5-27B update under Megatron-MIMO, LLM F+B execution time is
  tightly clustered ($1.2\times$ p90/p10, median 0.64\,s), whereas ViT F+B
  time spans $0.02$--$4.34$\,s ($16.9\times$ p90/p10) with virtually no
  correlation to the LLM ($r = -0.01$). Among the 126 microbatches within
  $\pm 5\%$ of the median LLM time, ViT time still varies by $163\times$.

  Under a coupled 1F1B schedule,
  the ViT can stay only a small, fixed number of microbatches ahead of the
  LLM. Whenever a burst of visually heavy microbatches arrives, ViT-produced outputs drain quickly and stall the LLM,
  even though average ViT capacity over the update is sufficient. For
  example, in Figure~\ref{fig:coupled_scheduling}(a), the ViT finishes the
  light \texttt{F2} early and idles under 1F1B instead of advancing to the
  heavy \texttt{F3}, which later arrives too late for the LLM.

    \emph{(2)~ViT forward--backward asymmetry.} ViT backward passes take $2.6\times$ longer at the median (and up to $3.6\times$ on heavy visual batches) than forward passes due to higher compute demand and activation recomputation, whereas LLM passes stay tightly clustered around
  0.28\,s forward with a $1.3\times$ median backward-to-forward ratio
   (Figure~\ref{fig:microbatch_workload}(b)). Although median ViT execution (0.24\,s F+B) is much faster than the LLM (0.64\,s), 25\% of ViT backward passes exceed the median LLM backward time and 11\% exceed an entire median LLM F+B wave, peaking at 3.36\,s. Beyond their longer duration, unlike ViT forward passes, each backward pass cannot start until the LLM returns its feature gradients.

    Because 1F1B strictly alternates forward and backward passes, the ViT frequently sits idle waiting for gradients and then executes a lengthy backward pass before producing the next features. In
    Figure~\ref{fig:coupled_scheduling}(a), after \texttt{F4}, the ViT must wait for \texttt{B3} gradients from the LLM (blue arrow) and then run a long \texttt{B3}; this delays \texttt{F5} (orange arrow) past the LLM's \texttt{B4}, opening a vision-coupling bubble.

   DistTrain mitigates these vision-coupling bubbles by simulating the 1F1B pipeline and
   heuristically selecting microbatches whose forward costs match available
   pipeline intervals~\cite{disttrain}. However, because it retains the coupled 1F1B
   schedule and primarily matches forward intervals, it cannot eliminate
   backward-induced disruptions: the ViT still stalls on
   gradient waits instead of advancing upcoming forwards, and heavy backward
   passes still monopolize the encoder and starve the LLM. In
   Figure~\ref{fig:coupled_scheduling}(b), even after reordering, waiting on the LLM's \texttt{B3} and executing the heavy ViT \texttt{B3}
   still postpone \texttt{F6} and expose a mid-update coupling bubble.

  \paragraph{Vision-boundary bubbles.}
  A vision-boundary bubble arises from data dependencies at the two ends of an update (Figure~\ref{fig:coupled_scheduling}(a)): at the head, the LLM cannot begin  its first microbatch until initial visual features arrive (\texttt{F1}); at
  the tail, the next update cannot begin until the final ViT backward pass
  completes (\texttt{B6}).
   DistTrain shrinks these bubbles by placing the lightest visual microbatches
  at the head and tail (\texttt{2} and \texttt{4} in
  Figure~\ref{fig:coupled_scheduling}(b))~\cite{disttrain}, yet reordering alone is only best-effort. Because it leaves microbatch modality composition unchanged, boundary microbatches still carry residual visual load, and the heaviest boundary rank still gates the cluster as a straggler.

  Take the tail as an example: across all 64 LLM stage-0 ranks in a representative Qwen3.5-35B-A3B update,
  the worst-rank gap between the last LLM backward pass and the optimizer step drops from 3.23\,s under Megatron-MIMO
  to 0.90\,s under DistTrain, still leaving 28\% of the tail bubble intact and delaying the next update.

  \paragraph{Bubble propagation.}
  Although a vision-induced bubble originates on an individual LLM DP replica, collective communications quickly propagate its impact across the cluster. Mid-update, MoE token all-to-all exchanges stall peer replicas sharing an EP group (where EP shares GPUs with the
  non-expert DP dimension), and setups enabling global-batch MoE load-balancing loss~\cite{qiu2025demons} further
  synchronize routing statistics across all DP replicas.
  At the end of the update, DP gradient all-reduce blocks every remaining replica from entering the optimizer step
  until the slowest replica finishes, allowing a stall originating on a single ViT rank to hold up progress across all
  LLM GPUs.

  \section{Observations and Our Approach}
  \label{sec:optimization_opportunities}

  \subsection{Rethinking 1F1B Dependencies}
  \label{sec:beyond_1f1b}

  Existing disaggregated VLM training systems~\cite{megatron-mimo, disttrain} inherit 1F1B scheduling from LLM training by treating the ViT as an additional pipeline stage.
  The rationale behind 1F1B is twofold: respecting \emph{computational dependencies}, arising from the exchange of activations and gradients across stages, and satisfying \emph{memory-induced dependencies}, arising from the need to complete earlier backward passes to reclaim memory for subsequent forward passes.

  Our key observation is that the structural asymmetry of VLMs makes memory-induced dependencies removable at little cost, while still respecting computational dependencies.
  Rather than partitioning a large model into a chain of stages, the VLM pipeline connects two distinct models, with the ViT at the pipeline head.
  This allows the ViT to reconstruct its entire activation state directly from training inputs.
  By discarding the ViT's intermediate activations altogether and reconstructing them on demand, we eliminate the need for backward passes to reclaim memory for subsequent forward passes.
  The ViT can thus advance feature production independently of backward progress, preventing local gradient stalls from cascading across the training cluster.

  Although full ViT recomputation may incur additional computation, two further properties of VLMs make this cost modest.
  First, visual encoding generates massive intermediate activations, particularly for high-resolution images and long videos, making activation recomputation already a standard necessity.
  Second, the ViT accounts for only a small fraction of VLM computation and occupies far fewer GPUs ($\sim10\%$ of the cluster) than the LLM, making full ViT recomputation relatively inexpensive in terms of cluster-wide computation.

  Relaxing 1F1B does require the ViT side to store additional unconsumed visual features for in-flight microbatches,
  but only the final projected embeddings (rather than multi-layer ViT activations) are retained, so buffering even an entire
  update's features takes only a few gigabytes per ViT rank.

  \subsection{Exploiting Vision-Text Asymmetry}
  \label{sec:independent_llm_work}
Even without vision-coupling bubbles, vision-boundary bubbles remain. Our key insight is that visual and textual sequences are not equivalent: text-only sequences require neither ViT forward nor backward computation. Scheduling text-only microbatches at both ends of an update allows the LLM to make independent progress, overlapping with initial ViT forward and final ViT backward computation. This provides an opportunity to hide vision-boundary bubbles without violating computational dependencies.

  Unfortunately, existing training pipelines produce virtually no text-only microbatches (as few as 0.02\%).
  We find that this scarcity stems not from the underlying data distribution, but from an artifact of \emph{hybrid packing}        (\S\ref{sec:dataset_composition}).
  Across a 5\% random sample of updates (1,485 updates, 1.14\,M
  microbatches) from our production VLM training dataset, text-only sequences consistently contribute roughly 69\% of all training tokens, with 91.3\% of updates falling within the narrow 68\%--70\% range. Yet hybrid packing reduces the fraction of text-only microbatches to merely 0.02\%, effectively obscuring the abundant opportunities for independent LLM execution.

These results suggest that each update already contains abundant text-only work to hide vision-boundary bubbles, but hybrid packing disperses this work across mixed-modality microbatches, unnecessarily coupling its execution with the ViT. By reorganizing sequences within each update into text-only microbatches without changing its constituent training samples, we can expose this latent execution independence and exploit it to eliminate vision-boundary bubbles.

  \begin{figure}[tbp]
    \centering
    \includegraphics[width=\linewidth]{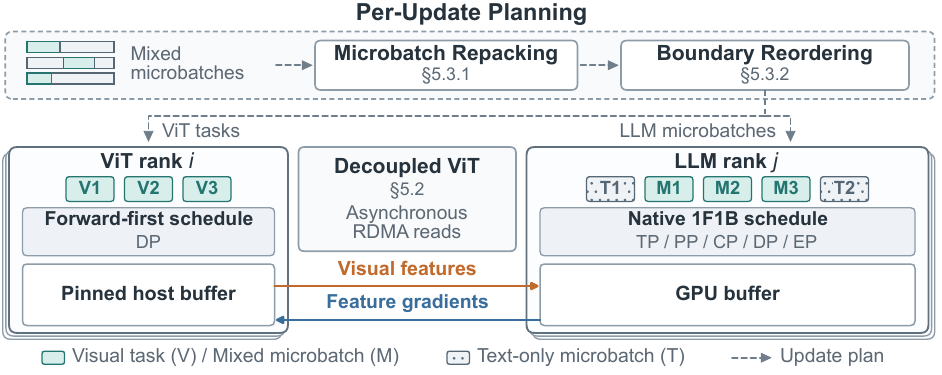}
    \caption{Overview of \Me{}. ViT tasks \texttt{V1}--\texttt{V3} supply visual
      features for mixed microbatches \texttt{M1}--\texttt{M3}. Solid arrows
      show the direction of feature and gradient transfers over RDMA.}
    \label{fig:architecture}
\end{figure}

%% file: chap/design.tex
\section{Design}
\label{sec:design}

\subsection{\Me{} Overview}

We design \Me{}, a disaggregated VLM pretraining system that removes the vision encoder from the LLM critical path by
  eliminating both classes of vision-induced bubbles identified in \S\ref{sec:why_bubbles_persist}.
  Figure~\ref{fig:architecture} shows the overall architecture of \Me{}, which separates per-update planning from decoupled ViT--LLM
  execution across dedicated GPU pools.

  Before each update executes,
  \emph{Microbatch Repacking} (\S\ref{sec:repacking}) regroups sequences within the update to form text-only microbatches
  while preserving the exact set of training samples and the number of microbatches.
  \emph{Boundary Reordering} (\S\ref{sec:boundary_reordering}) then schedules these text-only microbatches at both ends of each LLM DP replica's execution schedule to hide \emph{vision-boundary bubbles}.
  During execution, \emph{Decoupled ViT (DViT)} (\S\ref{sec:dvit}) breaks the memory-induced dependencies of 1F1B between the two GPU pools
  through per-rank asynchronous buffers accessed via RDMA. ViT ranks run all visual forwards in advance and buffer the resulting visual features in pinned host memory,
  allowing LLM ranks to retrieve features and ViT ranks to retrieve gradients on demand. This decouples the execution of the two GPU pools, eliminating mid-update \emph{vision-coupling bubbles}.

\subsection{Decoupled ViT}
  \label{sec:dvit}
\begin{figure}[tbp]
  \centering
  \captionsetup{skip=4pt}
  \begin{minipage}[t]{3.48in}
    \includegraphics[width=\linewidth]{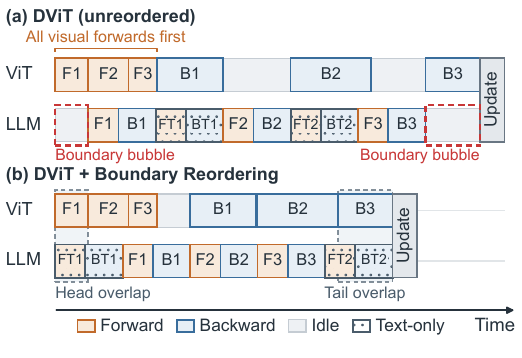}
    \caption{DViT schedules. Boundary Reordering moves text-only
      microbatches (dotted) to both ends of the update to hide stalls.}
    \label{fig:dvit_scheduling}
  \end{minipage}\hfill
  \begin{minipage}[t]{2.62in}
    \includegraphics[width=\linewidth]{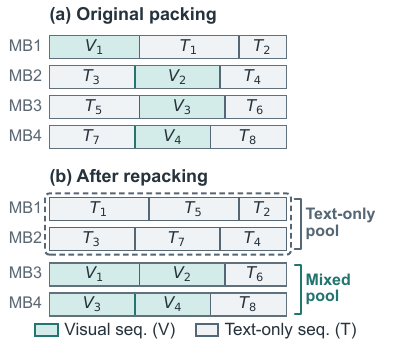}
    \caption{Microbatch Repacking groups the same sequences into two
      text-only and two mixed microbatches.}
    \label{fig:repacking}
  \end{minipage}
\end{figure}

  Building on \S\ref{sec:beyond_1f1b}, \emph{Decoupled ViT} (DViT) eliminates mid-update vision-coupling bubbles by
  separating ViT and LLM scheduling across pre-allocated asynchronous buffers transferred over RDMA
  (Figure~\ref{fig:dvit_scheduling}(a)).

  \paragraph{Forward-first ViT scheduling.}
  During an update, the LLM depends on ViT forward outputs for every visual microbatch,
  whereas it does not depend on ViT backward completion until the final optimizer step. To keep visual features continuously available,
  DViT executes all assigned visual forward passes on each ViT
  rank first, and only then runs backward passes as feature gradients arrive (Figure~\ref{fig:dvit_scheduling}(a)).
  Meanwhile, the LLM keeps its internal 1F1B schedule unmodified. Separating the two phases ensures
  that neither gradient waits nor heavy ViT backward passes can ever postpone
  feature production, allowing the ViT to stay continuously ahead of LLM
  demand. To keep ViT HBM usage bounded, DViT discards intermediate
  activations after each forward pass and recomputes them
  during the backward pass, consistent with standard ViT
  activation recomputation (\S\ref{sec:beyond_1f1b}).

  \paragraph{Asynchronous communication.}
  Forward-first ViT scheduling alone cannot fully decouple the two GPU pools: conventional two-sided P2P communication (e.g., NCCL \texttt{send/recv}) still blocks producers when consumers are not yet ready.
  To eliminate this communication-induced dependency, each communicating rank (all ViT ranks and one designated rank per LLM DP
  replica) pre-registers an RDMA buffer with a dedicated slot for each exchanged visual tensor. Once a
  producer finishes writing a tensor into its buffer slot, it sends a non-blocking ready notification (carrying the tensor identifier and slot metadata) and immediately proceeds to subsequent work, while the consumer asynchronously pulls the tensor via a one-sided RDMA read (LLM ranks pull visual features; ViT ranks pull feature gradients).
  These control signals are decoupled from data transfer via lightweight point-to-point channels between communicating peers.

By default, ViT ranks allocate their buffers in pinned host memory, whereas LLM ranks place theirs in GPU memory: ViT ranks use pure data parallelism without mid-update cross-node communication, so offloading tensors over PCIe overlaps cleanly with ViT compute (and stays directly accessible over RDMA), whereas placing LLM buffers in GPU memory lets fetched features enter computation directly without a host-to-device copy. If GPU memory is tight, LLM buffers can also be moved to the host side.

  Because each rank buffers only the visual tensors assigned to it within
  an update, per-rank buffer demand depends on local visual workload
  rather than cluster size. Moreover, since each feature tensor and its
  gradient share the same shape and are strictly serialized by data
  dependency, both sides reuse each slot in place for its gradient without release synchronization, halving peak buffer occupancy. Overall, peak occupancy stays under 1.8\,GiB per rank in our deployments (\S\ref{sec:microbenchmarks}).

  \subsection{Hiding Boundary Bubbles}
  \label{sec:hiding_boundary}

  Building on our observation in \S\ref{sec:independent_llm_work},
  \Me{} hides vision-boundary bubbles through two lightweight planning steps before each update: \emph{Microbatch Repacking} consolidates text-only sequences into dedicated microbatches, and \emph{Boundary Reordering}
  schedules them symmetrically at both ends of each LLM DP replica's execution schedule
  (Figure~\ref{fig:dvit_scheduling}(b)).

  \subsubsection{Microbatch Repacking}
  \label{sec:repacking}
  Although text-only sequences account for $\sim$69\% of tokens per update,
  hybrid packing scatters them across mixed microbatches. To supply the LLM
  with independent work at both ends of an update, we reconstruct
  text-only microbatches from these scattered sequences without changing the
  training data. Microbatch Repacking achieves this by partitioning the
  existing microbatch slots within each update into a \emph{text-only pool}
  (sized to a target fraction) and a \emph{mixed pool}, and redistributing
  sequences via best-fit decreasing bin packing~\cite{johnson1974worst} while preserving
  exact sequence membership, as shown in Figure~\ref{fig:repacking}.

  Sequences containing visual inputs are restricted to the mixed pool and placed
  first because they have fewer eligible destinations; text-only sequences
  fill the text-only pool first and spill into the mixed pool as needed. If no
  feasible packing exists within the original microbatch capacities, the
  planner decrements the text-only target and retries, falling back to the
  original packing if necessary.

  In our deployments, we set the text-only target to 25\% of each update. This
  target sits well below the $\sim$69\% text-only token share, so repacking
  succeeds reliably without over-concentrating visual inputs into a few
  heavy microbatches, while still yielding roughly eight text-only waves per
  LLM DP replica in a 32-wave update (ample to cover pipeline warmup
  at the head and trailing ViT backward drain at the tail).

  \subsubsection{Boundary Reordering}
  \label{sec:boundary_reordering}
  Given the repacked text-only microbatches, Boundary Reordering splits each LLM
  DP replica's text-only waves evenly between the head and the tail of the update
  (Figure~\ref{fig:dvit_scheduling}(b)). Head text-only waves overlap initial
  ViT feature production, while tail text-only waves let the LLM finish all
  visual backward passes early so the ViT drains its remaining backward passes
  before the optimizer step.

  To degrade gracefully when an update contains fewer text-only microbatches
  (e.g., during vision-heavy training stages), we also sort the visual
  microbatches in between so that lighter visual workloads sit near both edges
  and heavier ones sit toward the middle. Crucially, unlike DistTrain, which
  must simulate a coupled 1F1B pipeline to match intermediate intervals
  (\S\ref{sec:why_bubbles_persist}), DViT completely decouples mid-update
  execution; \Me{} therefore needs no pipeline simulation and can rely on this simple symmetric ordering alone.

  \subsubsection{Training Equivalence}

  Mathematically, neither microbatch repacking nor boundary reordering alters the training
  loss or update gradient. Both transformations operate strictly within a
  single update while model parameters $\theta$ remain fixed until the
  optimizer step, and repacking preserves the exact multiset of training
  sequences $\mathcal{S}$ in the update without splitting or dropping any
  sequence.

  Because packed VLM training applies sequence-isolated
  attention masks and token-wise normalization (RMSNorm or LayerNorm), each
  sequence $s \in \mathcal{S}$ yields an independent language-modeling
  loss $\ell(s; \theta)$ and gradient $\nabla_{\theta}\ell(s; \theta)$,
  regardless of which sequences share its microbatch or when that
  microbatch executes. The update gradient is therefore
  \[
    \nabla_{\theta}\mathcal{L}(\mathcal{S}; \theta)
    = \frac{1}{Z} \sum_{s \in \mathcal{S}} \nabla_{\theta}\ell(s; \theta),
  \]
  where $Z$ is the total number of loss tokens in the update.
  Since gradient accumulation is mathematically commutative and associative, \Me{}
  preserves the same gradient in theory.
  In practice, changes in microbatch composition and execution order may alter the order of floating-point operations, introducing minor numerical discrepancies. These discrepancies remain negligible in our experiments (at most 0.0402\% relative loss difference), comparable to the routine numerical
  variance introduced by changing the data-parallel degree,
  non-deterministic GPU execution across runs, or workload balancing and microbatch reordering in prior systems~\cite{kimi-k25,megascale-omni,disttrain}.

  For MoE models, the same invariance holds for sequence-level auxiliary
  losses and update-level global load-balancing
  objectives~\cite{qiu2025demons} (used in our experiments), as each
  token's routing decision depends only on its own sequence and the
  update-level routing distribution over $\mathcal{S}$ is unchanged.

%% file: chap/evaluation.tex
\section{Evaluation}
  \label{sec:eval}
\subsection{Experimental Setup}

  \label{sec:compared_systems}
  \textbf{Compared systems.} We compare against two disaggregated baselines (\emph{Megatron-MIMO} and
  \emph{DistTrain}) and one co-located baseline (\emph{DEP}).

  \begin{itemize}

  \item \underline{Megatron-MIMO.}
  We use Megatron-MIMO's disaggregated (``non-colocated'') execution~\cite{megatron-mimo} as our disaggregated baseline, retaining its default ViT--LLM communication bridge and coupled 1F1B execution schedule.

  \item \underline{DistTrain.}
  We implement DistTrain's
  core scheduling optimizations (\emph{intra-microbatch reordering} and
  \emph{inter-microbatch reordering})~\cite{disttrain} on top of Megatron-MIMO.
  We do not implement DistTrain's \emph{adaptive model orchestration}:
  at the GPU scales considered in this paper, the space of feasible
  parallelism configurations is small, and we manually select a well-tuned
  configuration shared across all disaggregated systems (Table~\ref{tab:experiment_config}).

  \item \underline{DEP (Co-located).}
  We compare against DEP~\cite{kimi-k25} (Decoupled Encoder Process), the
  co-located VLM training framework from Kimi~K2.5, which places both the ViT and the LLM on the same GPU pool and divides each update into three
  sequential phases: (1)~\emph{ViT forward}, in which all GPUs act as
  data-parallel ViT replicas with load-balanced visual inputs to compute
  visual features, publish them, and discard intermediate activations;
  (2)~\emph{LLM execution}, in which all
  GPUs switch to the LLM to run standard forward and backward passes; and
  (3)~\emph{ViT backward}, in which all GPUs switch back to the ViT to
  recompute activations and perform backward propagation.

  \item \underline{\Me{}.}
  We implement \Me{} on top of Megatron-MIMO. To realize DViT, we replace the native ViT--LLM communication bridge with our asynchronous RDMA pipeline built on the Mooncake Transfer Engine~\cite{mooncake} for one-sided RDMA
transfers and ZeroMQ~\cite{zeromq} for point-to-point control signaling. On the data pipeline side, we integrate Microbatch Repacking and Boundary Reordering.

  \end{itemize}

  \label{sec:exp_setup}
  \paragraph{Testbed.}
  All our experiments run on a 34-node GPU cluster (272 GPUs, 8 per node) with high-bandwidth intra-node GPU interconnects and eight 400\,Gb/s RDMA NICs per node.
  Each node is equipped with 2\,TiB of host memory and runs Ubuntu~24.04.3~LTS with NVIDIA driver~580.105.08.
  All systems run in the same environment, using the same PyTorch (2.9.1), CUDA (13.0), NCCL (2.27.7), and Megatron-LM (Megatron Core and Megatron-Bridge) versions.

  \paragraph{Models and parallelism configurations.}
  We evaluate three Qwen3.5~\cite{qwen3.5} model variants: Qwen3.5-35B-A3B,
  Qwen3.5-122B-A10B, and Qwen3.5-27B. The first two use sparse MoE LLM
  backbones, whereas Qwen3.5-27B uses a dense LLM backbone; all three
  share the same 27-layer, 1,152-hidden-size ViT
  encoder ($\sim$415\,M parameters) supporting dynamic-resolution images and videos, differing only in the projector output dimension and the LLM backbone.

  Table~\ref{tab:experiment_config} lists the GPU allocations, global
  batch sizes (GBS), and parallelism configurations. All end-to-end
  experiments use 32\,waves (microbatches per LLM DP replica) per update,
  yielding identical LLM parallelism and GBS across all four systems.
  Disaggregated systems (Megatron-MIMO, DistTrain, and \Me{}) allocate an
  additional dedicated ViT GPU pool alongside the 128 or 256 LLM GPUs,
  whereas co-located DEP executes both ViT and LLM on the 128 or 256 GPUs
  directly; all reported throughput metrics are normalized by each
  system's total GPU count.

  \begin{table}[tbp]
    \centering
    \small
    \setlength{\tabcolsep}{4pt}
    \caption{End-to-end training configurations (32\,waves per update).
      All systems share the same LLM parallelism and GBS; disaggregated
      systems allocate a dedicated ViT pool, whereas DEP co-locates ViT
      and LLM across all 128 or 256 GPUs.}
    \label{tab:experiment_config}
    \begin{tabular}{@{}llrcll@{}}
      \toprule
      Config & Model & GBS & \makecell{GPUs \\ (Disagg.\ / DEP)} &
        LLM Parallelism & \makecell[l]{ViT Parallelism \\ (Disagg.\ / DEP)} \\
      \midrule
      \texttt{35B-128}  & Qwen3.5-35B-A3B   & 1024 & 16+128 / 128           & TP1, PP2, CP2, DP32, EP4 & DP16 / DP128 \\
      \texttt{122B-128} & Qwen3.5-122B-A10B &  256 & \phantom{0}8+128 / 128 & TP1, PP4, CP4, DP8, EP8  & DP8\phantom{0} / DP128 \\
      \texttt{122B-256} & Qwen3.5-122B-A10B &  512 & 16+256 / 256           & TP1, PP4, CP4, DP16, EP8 & DP16 / DP256 \\
      \texttt{27B-128}  & Qwen3.5-27B       &  256 & \phantom{0}8+128 / 128 & TP1, PP2, CP8, DP8       & DP8\phantom{0} / DP128 \\
      \bottomrule
    \end{tabular}
  \end{table}

  \paragraph{Dataset and metrics.}
  We train on a sampled subset of our internal production VLM pretraining
  dataset with a comparable image--text ratio, packing sequences into
  32,768-token microbatches via hybrid packing.

  After excluding warmup and profiling iterations, we evaluate two
  throughput metrics averaged over 16 steady-state updates:
  (1)~\emph{per-GPU token throughput} (ktokens/s/GPU) and (2)~\emph{per-GPU
  compute throughput} (TFLOP/s/GPU), both normalized by each system's
  total GPUs (combining ViT and LLM GPUs for disaggregated
  systems). To isolate vision-induced stalls on the LLM critical path, we
  additionally measure (3)~\emph{LLM attainment}
  ($T_{\mathrm{replay}}/T_{\mathrm{normal}}$,
  \S\ref{sec:vision_execution_overhead}) and paired replay oracle
  time ($T_{\mathrm{replay}}$) for disaggregated systems under each
  system's own microbatch order. Because caching full-batch visual
  features across 16 updates is memory-intensive, these paired measurements are collected on a single representative
  steady-state update; minor variation relative to the
  16-update throughput averages is therefore expected.

  \subsection{End-to-End Performance}
  \label{sec:e2e}

\begin{figure}[tbp]
    \centering
    \includegraphics[width=\linewidth]{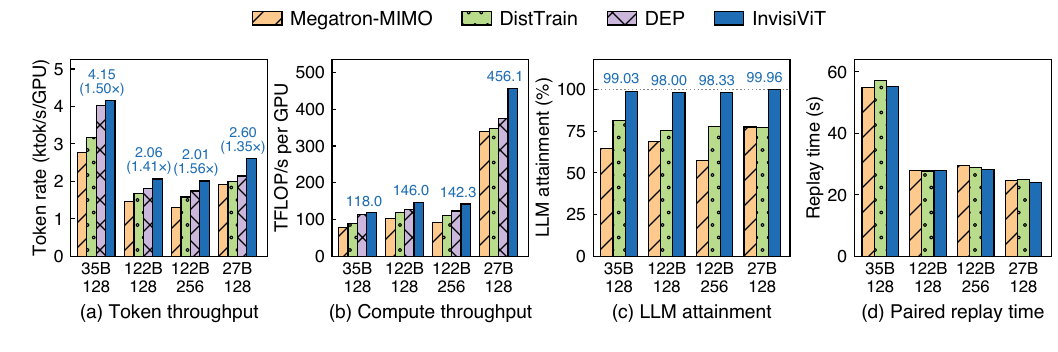}
    \caption{End-to-end performance across four configurations. In (a), parenthesized values on \Me{} bars denote speedups over Megatron-MIMO. Per-GPU metrics in (a)--(b) are normalized by total cluster GPUs; (c)--(d) include disaggregated systems only.}
    \label{fig:end_to_end_performance}
  \end{figure}

  Figure~\ref{fig:end_to_end_performance} summarizes the end-to-end
  performance of the compared systems across all four configurations.

  \paragraph{Throughput and compute efficiency.}
  \Me{} outperforms all baselines across every model and scale, achieving
  4.15, 2.06, 2.01, and 2.60\,ktokens/s/GPU (118.0, 146.0, 142.3, and
  456.1\,TFLOP/s/GPU) on \texttt{35B-128}, \texttt{122B-128},
  \texttt{122B-256}, and \texttt{27B-128}, respectively.

  Compared to disaggregated baselines, \Me{} delivers
  $1.35\times$--$1.56\times$ higher throughput than Megatron-MIMO and
  $1.23\times$--$1.31\times$ higher throughput than DistTrain.
  DistTrain's gain over Megatron-MIMO ($1.04\times$--$1.22\times$) is smaller
  than in its original paper~\cite{disttrain}, which compared against monolithic Megatron-LM (attaching the ViT directly inside the LLM's parallelism), whereas Megatron-MIMO already disaggregates the ViT onto a dedicated GPU pool and shares the same tuned allocation and parallelism configuration here.
  Consequently, DistTrain benefits only from load balancing and reordering while remaining constrained by coupled 1F1B scheduling. On the dense \texttt{27B-128} workload, DistTrain improves throughput by only 3.5\%
  over Megatron-MIMO, whereas \Me{} achieves a $1.35\times$ speedup.

  Compared to co-located DEP, which consistently outperforms the coupled
  disaggregated baselines, \Me{} achieves $1.03\times$--$1.22\times$
  higher per-GPU token and compute throughput across all four
  configurations (4.15 vs.\
  4.02\,ktokens/s/GPU on \texttt{35B-128}, 2.06 vs.\ 1.81 on
  \texttt{122B-128}, 2.01 vs.\ 1.74 on \texttt{122B-256}, and 2.60 vs.\
  2.14 on \texttt{27B-128}), showing that decoupled
  disaggregated execution surpasses co-location even after accounting for
  dedicated ViT GPUs.

  For DEP, profiling reveals a structural bottleneck in
  data-parallel co-located execution: replicating the ViT across all 128--256 GPUs fragments average per-GPU visual work, yet indivisible heavy items (e.g., long videos or high-resolution images) still create straggler ranks that stall the entire cluster at DEP's synchronous phase barriers. This occurs most visibly on \texttt{27B-128}, where a 3--4\,s straggler dominates a $\sim$1\,s average ViT backward phase. While adding dynamic sequence/context parallelism inside the ViT could mitigate single-item stragglers at the cost of extra complexity and communication, \Me{} avoids the issue naturally by consolidating visual work onto a small dedicated pool (DP8--DP16) and executing it asynchronously off the LLM critical path.

  \paragraph{LLM attainment.}
  Figure~\ref{fig:end_to_end_performance}(c) shows that these gains stem
  from effectively removing the ViT from the LLM critical path.
  While Megatron-MIMO and DistTrain achieve only 57.5\%--77.5\% and
  75.4\%--81.7\% LLM attainment, \Me{} reaches
  98.00\%--99.96\% across all four configurations, almost matching its paired replay oracle time $T_{\mathrm{replay}}$.

  Figure~\ref{fig:end_to_end_performance}(d) reports $T_{\mathrm{replay}}$
  across the disaggregated systems (LLM-only execution with precomputed,
  cached visual features), showing only minor variation across systems
  (within $\sim$5\%). These small differences arise because microbatch repacking and reordering slightly affect
  per-microbatch sequence composition, MoE expert routing balance, and
  pipeline timing on the LLM side. Because each system's attainment is
  normalized against its own paired $T_{\mathrm{replay}}$ on the identical
  update, these variations do not distort the isolation of vision-induced
  overhead; moreover, \Me{}'s $T_{\mathrm{replay}}$ matches Megatron-MIMO's ($0.995\times$--$1.050\times$),
  confirming that its near-100\% attainment reflects eliminated ViT stalls
  rather than an inflated LLM-only baseline.

  \paragraph{Scaling.}
  Doubling the cluster from \texttt{122B-128} (136\,GPUs) to
  \texttt{122B-256} (272\,GPUs) exposes how well each system scales under
  wider collective synchronization. Based on 16-update average per-GPU
  throughput, Megatron-MIMO achieves 88.6\% weak-scaling efficiency (1.46
  to 1.29\,ktokens/s/GPU, an 11.4\% drop) as collective delay propagation
  intensifies, while DistTrain and co-located DEP reach 94.4\% (1.67 to
  1.58) and 96.1\% (1.81 to 1.74), respectively. By contrast, \Me{}
  achieves the highest weak-scaling efficiency at 97.6\% (2.06 to
  2.01\,ktokens/s/GPU), sustaining 98.33\% LLM attainment at 272\,GPUs.

  \subsection{Ablation Studies}

  \label{sec:ablation}
\begin{wrapfigure}{r}{0.52\linewidth}
    \centering
    \captionsetup{skip=4pt}
    \includegraphics[width=\linewidth]{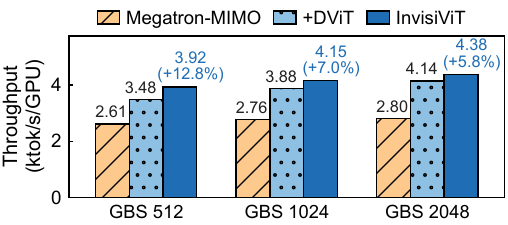}
    \caption{Ablation on \texttt{35B-128} across global batch sizes (16,
      32, and 64\,waves per update). Parenthesized values on \Me{} bars denote speedups over +DViT.}
    \label{fig:ablation_gbs}
  \end{wrapfigure}

  To isolate the contributions of decoupled ViT execution and boundary
  hiding, we evaluate three variants on \texttt{35B-128} across global
  batch sizes of 512, 1024, and 2048 (16, 32, and 64\,waves per update):
  \emph{Megatron-MIMO}, \emph{+DViT} (enabling DViT without repacking or
  boundary reordering), and \Me{}. Figure~\ref{fig:ablation_gbs} reports per-GPU token throughput.

  \Needspace{12\baselineskip}
  \noindent\textbf{Effects of DViT.}\quad
  Decoupling ViT scheduling accounts for the largest share of the speedup
  by eliminating mid-update vision-coupling bubbles.
  Under Megatron-MIMO execution, quadrupling GBS from 512 to 2048 raises
  throughput by only 7.4\%, because
  mid-update coupling stalls scale with the number of waves.
  Enabling DViT removes these stalls and yields gains that grow with GBS:
  \emph{+DViT} improves throughput over Megatron-MIMO by 33.4\% at
  GBS~512, 40.4\% at GBS~1024,
  and 47.8\% at GBS~2048.

  \paragraph{Effects of repacking and boundary reordering.}

  Adding Microbatch Repacking and Boundary Reordering yields a consistent
  further gain across all batch sizes, and its relative benefit grows as
  GBS decreases: \Me{} improves throughput over \emph{+DViT} by
  12.8\% at GBS~512, 7.0\%
  at GBS~1024, and 5.8\% at GBS~2048. This trend aligns with our analysis in \S\ref{sec:why_bubbles_persist}: vision-boundary bubbles are per-update edge stalls whose fraction of step time grows when updates
  have fewer waves. Notably, \Me{} at GBS~512
  already surpasses \emph{+DViT} at GBS~1024,
  allowing training to sustain high efficiency without inflating the
  global batch size solely to amortize vision-boundary stalls.

  \subsection{Microbenchmarks}
  \label{sec:microbenchmarks}

  \paragraph{DViT buffer footprint.} As shown in Table~\ref{tab:microbenchmarks},
  the global maximum per-rank host buffer occupancy on ViT ranks stays between 1.03 and
  1.73\,GiB across all configurations, negligible compared to host DRAM, and modest even when placed in
  GPU HBM on LLM ranks. Scaling out from
  \texttt{122B-128} to \texttt{122B-256} leaves peak per-rank occupancy
  almost unchanged (1.04 vs.\ 1.03\,GiB), confirming that
  forward--backward buffer reuse keeps per-rank memory consumption constant
  as the cluster size scales.
  \paragraph{Microbatch repacking efficiency.}
  Under standard hybrid packing, an update contains at most 4--16
  text-only microbatches ($\le 1.6\%$ of GBS), far too few to cover update
  boundaries across all LLM DP replicas. Microbatch Repacking consistently
  recovers roughly 25\% of every update as text-only microbatches, averaging
  254.8 (\texttt{35B-128}), 64.0 (\texttt{122B-128}), 127.6
  (\texttt{122B-256}), and 64.0 (\texttt{27B-128}), with tight worst-case minima (248, 64, 121, and 64). This provides ample independent LLM work at both
  update boundaries to achieve the 98.00\%--99.96\% LLM attainment in \S\ref{sec:e2e}.
\begin{table}[tbp]
  \centering
  \small
  \setlength{\tabcolsep}{0pt}
  \caption{Per-rank peak DViT buffer occupancy on the ViT side, per-update counts of text-only microbatches before and after Microbatch Repacking, and absolute relative training loss differences between \Me{} and Megatron-MIMO over 20 identical updates per configuration.}
  \label{tab:microbenchmarks}
  \begin{tabular*}{\linewidth}{@{\extracolsep{\fill}}lrrrrrrr@{}}
  \toprule
   & & Peak buffer & \multicolumn{1}{c}{Pre-repacking} & \multicolumn{2}{c}{Post-repacking} & \multicolumn{2}{c}{Relative loss difference} \\
  \cmidrule(lr){4-4}\cmidrule(lr){5-6}\cmidrule(l){7-8}
  Config & GBS & (GiB) & Max & Mean & Min & Max & Mean \\
  \midrule
  \texttt{35B-128}  & 1024 & 1.35 & 16 & 254.8 & 248 & 0.0402\% & 0.0252\% \\
  \texttt{122B-128} &  256 & 1.04 &  4 &  64.0 &  64 & 0.0096\% & 0.0042\% \\
  \texttt{122B-256} &  512 & 1.03 &  6 & 127.6 & 121 & 0.0103\% & 0.0073\% \\
  \texttt{27B-128}  &  256 & 1.73 &  4 &  64.0 &  64 & 0.0270\% & 0.0111\% \\
  \bottomrule
  \end{tabular*}

  \end{table}

  \paragraph{Training equivalence.}
  To empirically validate the equivalence analysis in \S\ref{sec:hiding_boundary}, Table~\ref{tab:microbenchmarks}
  reports the maximum and mean absolute relative training loss differences between \Me{} and Megatron-MIMO over 20 identical updates per configuration.

  Across all four configurations, the maximum relative difference is 0.0402\%,
  with per-configuration means of 0.0042\%--0.0252\% and a maximum absolute difference of $4.41\times 10^{-4}$.
  These minor differences arise from floating-point rounding under reordered gradient accumulation.

  \section{Beyond Bubbles: The I/O Story}
  \label{sec:io_story}

  At production scale, another key difference between VLM and LLM pretraining lies
  along the data-access path: VLM pretraining has more than $10\times$ as much training data as text-only LLM pretraining, raising a potential challenge.

  Similar to other large-scale training
  deployments~\cite{silod,meta-dsi}, our infrastructure separates dataset storage
  from GPU compute clusters across datacenters.
  Guided by prior work on
  ML data pipelines~\cite{quiver,plumber,chen2026olddog}, we initially expected remote fetching of
  visual inputs to become a data-loading bottleneck and introduce new
  I/O-induced bubbles on the GPUs.

  In practice, however, data loading rarely
  stalls training: in our \texttt{35B-128} configuration, each update consumes only $\sim$1.5\,GiB of visual media over $\sim$55\,s ($\sim$0.23\,Gbps aggregate). With over $100\times$ cluster bandwidth headroom and asynchronous prefetching, data loading is far from a
  bottleneck even at larger scales; instead, the dominant concern shifts to \emph{cross-datacenter (cross-DC) transfer volume and cost}.

\subsection{Vision-Induced Data-Access Overhead}
  \label{sec:vision_data_access_overhead}

  In our production environment, the VLM pretraining dataset reaches
  petabyte scale, with images and videos accounting for more than 90\% of its total size. Training jobs are routinely dispatched across
  multiple GPU clusters based on capacity and training stage. Each
  cluster's local high-speed parallel filesystem (e.g., CephFS or Lustre)
  is expensive per byte. For example, on major public clouds~\cite{aws-pricing,gcp-pricing,azure-pricing} (comparable to the storage and
  network pricing we encounter in production), managed Lustre parallel file storage starts at \$0.145/GB-month (\$145K
  per PB-month), over $6\times$ the cost of standard object storage (\$18K--\$23K per PB-month). Maintaining a full petabyte-scale replica at every training cluster is therefore prohibitively expensive.

  We instead maintain the complete dataset in a dedicated
  storage cluster and fetch data on demand at the active
  training cluster. This arrangement avoids maintaining
  a full replica at each training site, but introduces
  substantial traffic between the storage and training
  clusters. Depending on their locations, these transfers
  may cross national or continental boundaries and incur
  considerable data-transfer charges.

  At a representative cross-continental rate of \$0.08/GB
  (typical of \$0.02--\$0.09/GB cross-region object
  transfer pricing~\cite{aws-pricing,gcp-pricing,azure-pricing}), streaming 1\,PB of multimodal data
  incurs \$80K per run; across the 5--10 runs typical of ablations,
  multi-stage pretraining, and model iterations, cumulative transfer
  charges reach \$400K--\$800K, making visual data movement a substantial
  operational expense.

  \subsection{Media Redundancy}
  \label{sec:media_redundancy}

  A natural approach to curbing cross-DC traffic without replicating the full dataset is caching data locally at the training cluster. In
  large-scale pretraining, however, conventional wisdom holds that caching offers little benefit: as recent production studies note~\cite{chen2026olddog}, globally shuffled training sequences are rarely revisited within the useful lifetime of a cache, resulting in
  negligible hit rates.

   While this observation holds at the \emph{sequence} granularity, we find that it breaks down at the \emph{media-object} granularity in
  multimodal datasets. Our training dataset is organized into \emph{sources},
  each representing a data collection, such as a web crawl
  or Wikipedia, and containing training sequences and their
  associated images and videos. Even when distinct training sequences are not repeated, multiple sequences within the same source frequently reference the same underlying image or video, causing repeated cross-DC fetches of identical media content.

  \begin{figure}[!ht]
    \centering
    \captionsetup{skip=4pt}
    \includegraphics[width=0.75\linewidth]{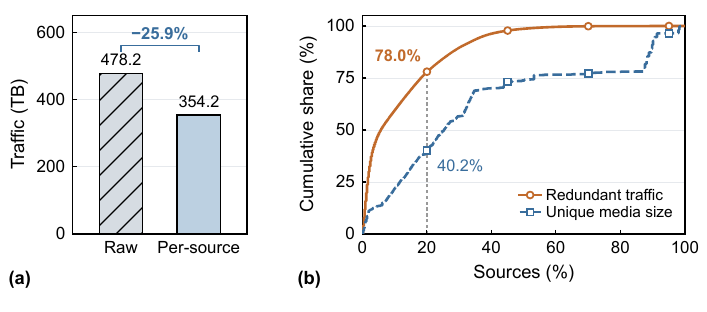}
    \caption{Media redundancy in a 478.2\,TB training subset. In (b), sources are ranked by descending redundant bytes.}
    \label{fig:media_profile}
  \end{figure}
  To characterize this
  reuse, we profile a representative 478.2\,TB subset of our petabyte-scale training dataset spanning 404
  sources (Figure~\ref{fig:media_profile}). Because most sources are
  ingested independently, deduplicating media within individual sources
  already cuts media traffic by 25.9\% (124.0\,TB of removable
  redundant traffic), leaving 354.2\,TB of unique media bytes, while requiring no global content-hash index across the petabyte-scale dataset.

  Moreover, this redundant traffic is heavily concentrated in a small subset of sources. As shown in Figure~\ref{fig:media_profile}(b), the top 20\% of sources account for only 40.2\% of the dataset's stored bytes, yet contribute 78.0\% of source-local redundant media traffic. Consequently, caching a small, well-chosen subset of media objects at the training cluster can eliminate
  most repeated cross-DC transfers without copying the full dataset.

  \subsection{Plan-Aware Media Caching}
  \label{sec:plan_aware_caching}
  Although media reuse is heavily concentrated, global shuffling spreads
  repeated accesses to the same object far apart, causing online caches
  like LRU to suffer pollution from one-shot media. Unlike general
  storage workloads, however, large-scale pretraining executes a
  deterministic \emph{training plan} that is known ahead of time for
  reproducibility and fault-tolerant resumption. \Me{}
  exploits this foreknowledge to bypass online guessing and select media
  objects offline based on their expected traffic savings per cache byte.

  We allocate a
  small, capacity-bounded cache directory on the training cluster's
  existing parallel filesystem (typically a few
  tens of terabytes), shared across all ViT workers.

  At the storage cluster, we first deduplicate media within each source into shared \texttt{(source, offset)} identifiers and scan
  the training plan to count each object's accesses~$C$. Caching an object of size~$S$ after its first fetch saves $S(C-1)$ bytes of
  subsequent transfers for $S$ bytes of cache space, yielding a traffic-savings ratio of $C-1$ per byte. We greedily select
  repeated objects ($C > 1$) in descending order of $C-1$ until the cache budget is filled, and ship the resulting plan to the
  training cluster. During training, selected objects are pinned locally on first access for the remainder of the run, while all
  other objects bypass the cache, preventing one-shot pollution and strictly bounding local cache usage.
  In trace-driven replay on our 478.2\,TB training subset, a 60\,TB plan-aware cache eliminates 100\% (124.0\,TB) of
  all source-local redundant traffic, whereas online LRU captures only 25.7\% (31.9\,TB) at the same budget (and at 20\,TB, plan-aware caching captures 68.5\% vs.\ only 5.5\% for LRU).

%% file: chap/related.tex
\section{Related Work}

\paragraph{Multimodal LLM training systems.}
As discussed in §\ref{sec:background}, production VLM training systems fall into disaggregated and co-located camps.
Among disaggregated systems, DistTrain~\cite{disttrain} and Megatron-MIMO~\cite{megatron-mimo} isolate ViT and LLM
GPU pools, with DistTrain adding workload balancing and simulation-based microbatch reordering, while earlier multi-encoder systems such as
DistMM~\cite{distmm} focus on contrastive training without an LLM backbone.

Co-located systems place the vision encoder across the LLM GPU pool and adopt different execution strategies to
reduce bubbles: DEP~\cite{kimi-k25} adopts
a simple three-phase sequential schedule with data-parallel visual load balancing; Optimus~\cite{optimus} schedules encoder work into LLM pipeline bubbles via a two-stage bubble
scheduler; DIP~\cite{dip} partitions modalities into separate interleaved pipeline chunks and searches for dynamic
schedules online over visual sub-microbatches; and MegaScale-Omni~\cite{megascale-omni} multiplexes decoupled encoder
and LLM parallelism through an interleaved joint pipeline with embedding resharding.

In contrast, \Me{} avoids complex schedule simulation, online search, and co-location heuristics altogether,
eliminating vision-induced bubbles directly on a disaggregated pool through asynchronous forward-first ViT execution
and hiding vision-boundary bubbles with text-only microbatches.

\paragraph{Large-scale LLM training and pipeline scheduling.}
Extensive systems work optimizes distributed LLM training through hybrid multi-dimensional parallelism and memory
sharding, including Megatron-LM~\cite{megatron,megatron-scale}, DeepSpeed~\cite{deepspeed}, and PyTorch
FSDP~\cite{fsdp}.
To shrink intra-LLM pipeline bubbles, pipeline schedules have evolved from GPipe~\cite{gpipe} and PipeDream's
1F1B~\cite{pipedream} to interleaved 1F1B~\cite{megatron-scale}, Zero Bubble~\cite{zerobubble} (splitting input- and
weight-gradient passes), and bidirectional DualPipe~\cite{deepseek-v3}.

These optimizations focus exclusively on the LLM backbone and are orthogonal to \Me{}.
By removing the vision encoder from the LLM critical path through DViT and hiding update boundaries with text-only
microbatches, \Me{} lets the LLM pool run its native parallelism and pipeline schedules unmodified, directly
inheriting future LLM training advances.

%% file: chap/conclusion.tex
\section{Conclusion}
 We presented \Me{}, a production disaggregated VLM pretraining system that
  eliminates vision-induced bubbles through Decoupled ViT scheduling, Microbatch
  Repacking, and Boundary Reordering, while reducing cross-DC visual transfer
  costs via Plan-Aware Media Caching. Across dense and MoE models on up to 272
  GPUs, \Me{} achieves 98.00\%--99.96\% LLM attainment and outperforms both
  disaggregated and co-located baselines.